%% file: main.tex
\RequirePackage[T1]{fontenc}
\documentclass[journal]{IEEEtran}

\usepackage{amsmath,amssymb}
\usepackage{graphicx}
\usepackage{booktabs}
\usepackage{array}
\usepackage{cite}
\usepackage{url}
\usepackage{balance}

\graphicspath{{figures/}}
\newcommand{\JP}{J_{\mathrm{P}}}
\newcommand{\JPT}{J_{\mathrm{P,true}}}
\newcommand{\JPM}{J_{\mathrm{P,meas}}}
\newcommand{\Zin}{Z_{\mathrm{in}}}
\newcommand{\Zp}{Z_{\mathrm{p}}}

\title{Observation-Adaptive Annealed Local Micro-Genetic Optimization for Robust RF Plasma Impedance Matching}

\author{Kainan~Chen, Guoqing~Ma, and Shan~Yu%
\thanks{Kainan Chen is with the Department of Electrical and Computer Engineering, University of California San Diego, La Jolla, CA, USA (e-mail: kac086@ucsd.edu).}%
\thanks{Guoqing Ma is with the Institute of Automation, Chinese Academy of Sciences, Beijing, China; the School of Future Technology, University of Chinese Academy of Sciences, Beijing, China; and the State Key Laboratory of Brain Cognition and Brain-inspired Intelligence Technology, Chinese Academy of Sciences, Beijing, China.}%
\thanks{Shan Yu is with the Institute of Automation, Chinese Academy of Sciences, Beijing, China, and the State Key Laboratory of Brain Cognition and Brain-inspired Intelligence Technology, Chinese Academy of Sciences, Beijing, China (e-mail: shan.yu@nlpr.ia.ac.cn).}%
\thanks{Corresponding author: Shan Yu (e-mail: shan.yu@nlpr.ia.ac.cn).}}

\begin{document}
\maketitle

\begin{abstract}
Post-step RF plasma impedance matching in a bounded tunable network must reacquire low reflection despite measurement corruption and nominal-to-actual network mismatch. This paper proposes an Observation-Adaptive Annealed Local Micro-Genetic Algorithm (OBS-ALMGA) for a simulated 13.56-MHz L network. It retains Original ALMGA's warm-start, current-state-centered 12-member structure but regulates local actuator-search scale from recent measured-objective progression, using only scalar reflected-power feedback and applied capacitor state. Under high Gaussian noise and run-wise-fixed random $L_m/L_t$ mismatch, OBS attains 97.56\%/95.45\% strict success at $\pm5\%$/$\pm10\%$, versus 88.61\%/87.90\% for Original and 82.17\%/64.44\% for calibrated model-based FF+PI. Paired OBS--Original success gains are 7.17--8.95 percentage points and mean recovery reductions are 275.2--361.6 plant evaluations across mismatch tiers. The benefit is broad rather than universal: recursive measurement drift slows OBS recovery, and severe P03 cells retain a small disadvantage. Evidence is simulation-only, uncertainty is fixed within each run, and evaluation count is not physical matching time.
\end{abstract}


\input{sections/01_introduction}
\input{sections/02_related_work}
\input{sections/03_system_model}
\input{sections/03a_closed_loop_architecture}

\input{sections/04_methods}
\input{sections/05_experimental_setup}
\input{sections/06_results}
\input{sections/07_discussion}
\input{sections/09_conclusion}

\balance
\bibliographystyle{IEEEtran}
\bibliography{references}

\end{document}

%% file: sections/01_introduction.tex
\section{Introduction}

After an RF-plasma load transition, a 13.56-MHz matcher must move bounded $C_m/C_t$ actuators to recover low reflection \cite{LeeEtAl2021,RodriguezEtAl2024,SmithEtAl2026}. Online information may be limited to a corrupted scalar reflected-power objective, each sample consumes a plant interaction, and nominal network parameters may differ from the plant. This study asks how to regulate local actuator exploration within a finite budget under measurement corruption and run-wise-fixed $L_m/L_t$ uncertainty through $\pm10\%$.

The control problem is therefore both circuit-specific and information-constrained: the capacitors have finite ranges, the actual matching inductances remain hidden, and scoring truth is unavailable to the online controller.

A persistently small search radius stabilizes nearby solutions but relocates slowly; a broad radius relocates but can keep dispersing candidates after reaching a low-reflection basin. Original Annealed Local Micro-Genetic Algorithm (Original ALMGA) uses a predetermined coarse-to-fine schedule, so difficult and already stabilized reacquisitions receive the same generation-indexed contraction.

The proposed Observation-Adaptive Annealed Local Micro-Genetic Algorithm (OBS-ALMGA) retains Original ALMGA's warm start, current-state-centered micro-population, elitist selection, actuator bounds, and lack of global restart. It regulates the normalized $C_m/C_t$ search radius $\boldsymbol{\sigma}$ by holding, contracting, or boundedly re-expanding it from recent measured reflected-power progression. The rule neither identifies noise severity nor receives the true objective, actual inductances, complex input impedance, or an offline optimum.

Original ALMGA isolates observation-driven scale regulation; Standard GA, Fixed Small-Step GA, and derivative-based gradient descent (DGD) test scalar feedback alone. Calibrated model-based feedforward-plus-PI (FF+PI) is an unequal-information engineering reference. All paper-facing OBS runs reuse the frozen plants, matched initial states, disturbances, seeds, bounds, budget, feasibility decisions, and scoring rules.

The contributions are:
\begin{enumerate}
    \item an observation-adaptive, derivative-free local controller for bounded scalar-feedback RF matching, integrated into the warm-start 12-member ALMGA structure;
    \item a frozen paired six-method benchmark under combined matching-network and sensing uncertainty, with failure-retaining recovery and outcome-independent feasibility screening; and
    \item a formal controller-information abstraction and literature-informed implementation path, accompanied by explicit recursive-drift, severe-P03, and simulation-only evidence boundaries.
\end{enumerate}

The paper also gives a literature-grounded detector-to-actuator realization consistent with these information paths. It is an implementation blueprint within a simulation study, not hardware or physical-timing validation.

%% file: sections/02_related_work.tex
\section{Related Work}

\subsection{RF Plasma Loads and Matching Networks}

RF-plasma impedance varies with discharge state, power, pressure, waveform, and measurement reference plane. Etch measurements, cold/hot-state studies, and pulsed-ICP simulations report substantial electrical-load changes across operating state, startup, and the E--H transition \cite{LeeEtAl2021,KangKu2018,QuEtAl2020}. These results motivate a variable complex load as the immediate electrical object of matching, while cautioning that values measured at probes, transmission lines, match outputs, and intrinsic plasma boundaries are not directly interchangeable.

Two-reactance L networks can transform such loads toward the generator impedance. Jurkov \emph{et al.} reported adjustable load-plane values for an ICP-oriented tuner, which provide the benchmark anchors used here \cite{JurkovEtAl2017}. Self-consistent plasma--circuit analysis, multifrequency matching, and reduced-sensing load identification further show that component choice, harmonic objectives, and sensing architecture shape matching performance \cite{GaoEtAl2022,CaoEtAl2024,WangEtAl2019,ZerehpoushEtAl2025}. L-network modeling and control for semiconductor plasma etch supplies additional application context \cite{RodriguezEtAl2024}. The cited load values anchor the benchmark; they are not reinterpreted as de-embedded chamber trajectories.

\subsection{Automatic Matching and Control}

Model-based matching identifies or assumes network dynamics, reconstructs impedance, and maps an estimated load to actuator commands, often with residual feedback. Reported examples include identified-process LQR, nonlinear feedforward/feedback for an L network, and neural-surrogate plasma--circuit optimization \cite{Kim2004,RodriguezEtAl2024,CaoEtAl2024}. They motivate the calibrated FF+PI comparator as a strong engineering reference with richer online information, rather than a deliberately weak baseline.

That information distinction matters experimentally. A controller that observes complex input impedance and retains an inverse model or calibrated map can infer a load estimate before applying feedback, whereas a scalar reflected-power search sees only objective values at commands it has already evaluated. Comparing the two remains useful for engineering context, provided the sensing and modeling asymmetry is stated rather than treated as algorithmic equality.

Circuit studies separately show why nominal and actual networks should be distinguished. Load variation can reduce the match margin of an L network; Q-based T/Pi analysis exposes stability and harmonic-rejection tradeoffs; and sensitivity, parasitic, measurement, and tolerance studies show that component and process variation can shift the realized reflection response \cite{Chung2006,LiaoEtAl2011,TanEtAl2013,VasjanovBarzdenas2018}. These results motivate the present $L_m/L_t$ mismatch model but do not pre-establish closed-loop recovery under its paired disturbances, feasibility screen, initialization, and frozen controllers.

Objective-feedback alternatives move actuators from reflected power, VSWR, or $|\Gamma|$. Detector-based automatic matching, stochastic extremum seeking, numerical CCP matching, and gradient-descent plasma matching illustrate this route \cite{JainEtAl2021,ViolaEtAl2022,ChenEtAl2024,ShinHong2023}. They support scalar-objective control without implying a common detector, plant, initialization, or interaction budget.

They also leave open how a bounded local search should allocate exploration after a load step when the objective is corrupted and every probe consumes a plant interaction. That question differs from demonstrating that scalar feedback can drive a tuner under one fixed sensing and plant configuration.

Genetic algorithms provide derivative-free objective search, while micro-GAs reduce population cost and can address nonstationary objectives \cite{Krishnakumar1990}. Feedback-based evolutionary parameter control predates this work \cite{EibenEtAl1999}; relative objective and population information has been used to adapt differential-evolution variation parameters \cite{LiuLampinen2005}, and derivative-free trust-region methods regulate a spatial radius around sampled local models \cite{ConnEtAl2009}. OBS therefore does not claim adaptive step-size control in general. Its distinction is that recent measured scalar reflected-power progression regulates the Gaussian extent of a warm-start, current-state-centered $C_m/C_t$ micro-GA, without gradients, complex impedance, interpolation models, diversity statistics, a noise-level estimate, or actual plant parameters.

Original ALMGA's predetermined schedule cannot delay contraction or re-expand in response to one reacquisition, whereas gradient-history methods adapt directions or rates from gradient estimates. Pulsed-plasma dynamics also make plant-interaction count distinct from physical time \cite{SmithEtAl2026}. Consequently, the comparison must disclose both the unequal information of model-based FF+PI and the temporal limits of evaluation-count evidence.

\subsection{Gap Addressed Here}

Prior work does not establish whether corrupted scalar reflected-power progress can regulate a warm-start local micro-GA radius more effectively than a predetermined schedule in this bounded RF benchmark. We test that system-specific question against Original ALMGA, calibrated FF+PI, and three scalar-feedback baselines on frozen paired environments, while separating feasibility from recovery, retaining failures, disclosing unequal information and run counts, and preserving unfavorable cells.

%% file: sections/03_system_model.tex
\section{Plasma RF Matching System Model}

\subsection{Architecture and Reference Plane}

\begin{figure*}[!t]
\centering
\includegraphics[width=0.99\textwidth]{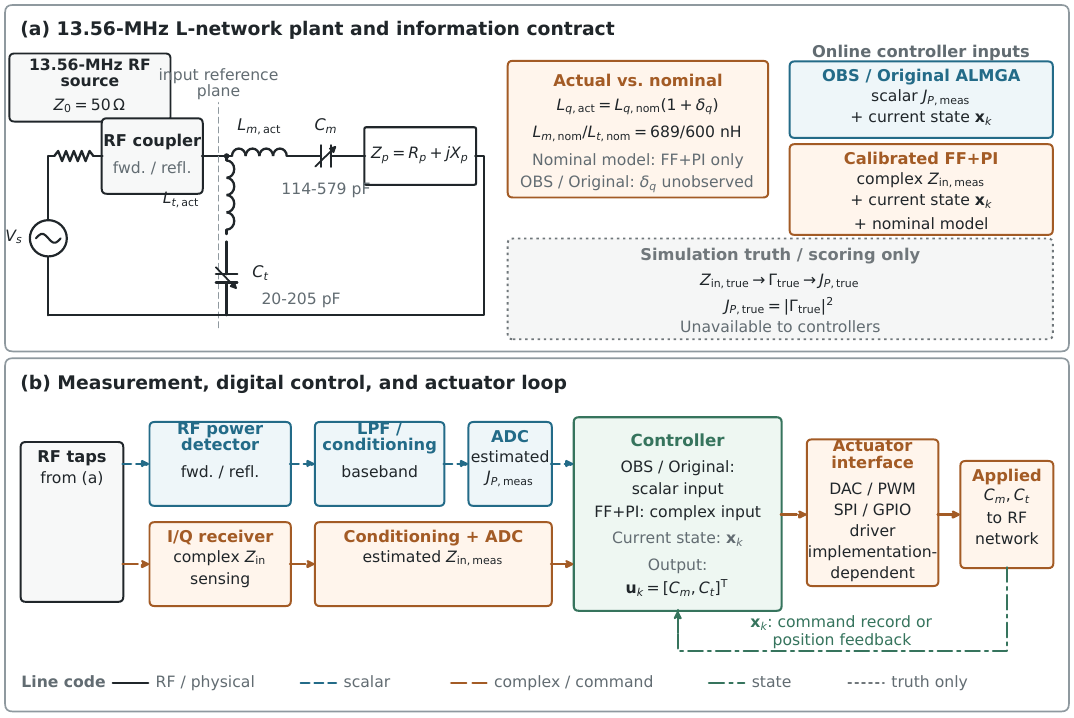}
\caption{RF matching system and conceptual closed-loop realization. (a) Formal L-network plant and controller-information contract: OBS/Original use scalar $\JPM$ plus actuator state, whereas calibrated FF+PI uses complex $Z_{\mathrm{in,meas}}$ and a nominal model; $\JPT$ is scoring-only. (b) Literature-informed detector/ADC/controller/actuator paths. Hardware timing is not modeled.}
\label{fig:architecture}
\label{fig:closed-loop-architecture}
\end{figure*}

Fig.~\ref{fig:architecture} combines the physical L network and formal information contract with a conceptual implementation path. Panel (a) fixes the input reference plane, actual-versus-nominal inductances, controller inputs, and scoring-only truth; panel (b) places RF-derived sensing, conversion, control, and actuation around the same plant.

A source with $Z_0=50~\Omega$ drives the lossless L network. Its chamber-side quantity is the equivalent load
\begin{equation}
\Zp=R_{\mathrm{p}}+jX_{\mathrm{p}}.
\end{equation}
For the nine ICP anchors, $\Zp$ is the adjustable load at the reported matching-network output plane \cite{JurkovEtAl2017}; the independent industrial value retains its source plane \cite{LeeEtAl2021}. Neither is relabeled as de-embedded intrinsic plasma impedance or merged into a measured trajectory.

\subsection{Lossless L-Network Equations}

The first branch contains the plasma load, $L_m$, and $C_m$ in series,
\begin{equation}
Z_1=\Zp+j\left(\omega L_m-\frac{1}{\omega C_m}\right),
\label{eq:z1}
\end{equation}
and the $L_t$--$C_t$ branch is connected in shunt. The input admittance and impedance are
\begin{align}
Y_{\mathrm{in}}&=\frac{1}{Z_1}-j\frac{\omega C_t}{\omega^2 C_tL_t-1},\label{eq:yin}\\
\Zin&=Y_{\mathrm{in}}^{-1}.\label{eq:zin}
\end{align}
The reflection coefficient and reflected-power ratio are
\begin{align}
\Gamma&=\frac{\Zin-Z_0}{\Zin+Z_0},\label{eq:gamma}\\
\JP&=|\Gamma|^2.\label{eq:jp}
\end{align}
With ideal elements, $1-\JP$ is a mismatch-limited delivered-power fraction, not total RF efficiency.

The normalized actuator command is
\begin{equation}
\mathbf{x}=\left[
\frac{C_m-C_{m,\min}}{C_{m,\max}-C_{m,\min}},
\frac{C_t-C_{t,\min}}{C_{t,\max}-C_{t,\min}}
\right]^{T}\in[0,1]^2.
\label{eq:normalized-control}
\end{equation}
All algorithms are clipped to the same physical bounds.

\subsection{Nominal Controller Model and Actual Plant}

The nominal matching-network inductances are
\begin{equation}
L_{m,\mathrm{nom}}=689~\mathrm{nH},\qquad
L_{t,\mathrm{nom}}=600~\mathrm{nH}.
\end{equation}
For the parameter-uncertainty study, the actual plant uses
\begin{align}
L_{m,\mathrm{actual}}&=L_{m,\mathrm{nom}}(1+\delta_m),\\
L_{t,\mathrm{actual}}&=L_{t,\mathrm{nom}}(1+\delta_t).
\label{eq:plant-uncertainty}
\end{align}
Only the simulated plant changes. FF+PI retains nominal inductances, whereas scalar-feedback methods receive neither perturbation nor actual component values. Every method is scored by true $\JP$ from the actual network in Eqs.~\eqref{eq:z1}--\eqref{eq:jp}.

\subsection{True and Measured Quantities}

The simulator retains $\JPT$ and $Z_{\mathrm{in,true}}$ only for scoring. Strict success uses $\JPT$, so a corrupted low reading cannot satisfy it; controllers receive only the online quantities in Fig.~\ref{fig:architecture}.

%% file: sections/03a_closed_loop_architecture.tex
\subsection{Implementation-Oriented Closed Loop}
\label{subsec:closed-loop-architecture}

Electronically reconfigurable tuning, RF-amplitude or quadrature detection, and MCU/ADC--switch control are established implementation precedents \cite{DeMingoEtAl2004,FirraoEtAl2008,VanBezooijenEtAl2010,KandalaSohn2022}. In Fig.~\ref{fig:closed-loop-architecture}, detection and conditioning precede the ADC; calibrated forward/reflected outputs can estimate $\JPM$, while a quadrature path can provide complex $Z_{\mathrm{in,meas}}$. OBS/Original consume the scalar estimate and actuator state; FF+PI receives the richer complex input.

One plant evaluation conceptually issues $[C_m,C_t]^T$, allows settling, senses and digitizes RF-derived quantities, estimates the controller input, and updates the search. Actuator state may come from the command record or position feedback. This literature-informed loop is neither measured physical latency nor hardware validation; sensing, actuation, and timing nonidealities remain unmodeled.

%% file: sections/04_methods.tex
\section{Optimization and Control Methods}

\subsection{Original ALMGA Foundation}

Original ALMGA receives only $\JPM$ and warm-starts at the applied command. Its 12 current-state-centered candidates are $\mathbf{x}_0+0.12\boldsymbol{\epsilon}$, $\boldsymbol{\epsilon}\sim\mathcal{N}(\mathbf{0},\mathbf{I})$; one equals $\mathbf{x}_0$, all are clipped to $[0,1]^2$, and sequential ranking retains two elites with a six-member crossover parent pool.

Its initial scale is $\boldsymbol{\sigma}_0=[0.15,0.15]^T$.
\begin{equation}
\boldsymbol{\sigma}_{g+1}=\max\!\left([0.005,0.005]^T,
0.88\boldsymbol{\sigma}_g\right),
\label{eq:original-sigma}
\end{equation}
where the elementwise maximum enforces a 0.005 floor. This predetermined relocation-to-stabilization schedule cannot respond to observed progress and uses no restart; Eq.~\eqref{eq:original-sigma} formally defines the archived predecessor visualization.

\subsection{Observation-Adaptive Scale Control}

OBS-ALMGA retains the population generation and selection operations above and changes only the mutation-scale schedule. Let
\begin{equation}
b_g=\min_{i\in\{1,\ldots,12\}} \JPM(\mathbf{x}_{g,i})
\label{eq:obs-generation-best}
\end{equation}
be the measured generation minimum. For the requested $W=20$ evaluations, complete-generation updates use
\begin{equation}
L=\left\lceil W/12\right\rceil=2,
\end{equation}
giving a 24-candidate lookback. For $g>L$, define
\begin{align}
\Delta_g &= b_{g-L}-b_g,\\
r_g &= \min\{b_{g-L},\ldots,b_{g-1}\}.
\label{eq:obs-progress}
\end{align}
The frozen scale update is
\begin{equation}
\boldsymbol{\sigma}_{g+1}=
\begin{cases}
\min(\boldsymbol{\sigma}_{\max},\alpha_{\uparrow}\boldsymbol{\sigma}_g),
& b_g-r_g\geq\delta_{\mathrm{worse}},\\
\max(\boldsymbol{\sigma}_{\min},\alpha_{\downarrow}\boldsymbol{\sigma}_g),
& b_g\leq J_{\mathrm{low}}\ \text{and}\ \Delta_g\leq\delta_{\mathrm{slow}},\\
\boldsymbol{\sigma}_g, & \text{otherwise},
\end{cases}
\label{eq:obs-sigma}
\end{equation}
with elementwise limits and constants
\begin{align}
\boldsymbol{\sigma}_0&=[0.15,0.15]^T,\nonumber\\
\boldsymbol{\sigma}_{\min}&=[0.005,0.005]^T,\quad
\boldsymbol{\sigma}_{\max}=[0.15,0.15]^T,\nonumber\\
\alpha_{\downarrow}&=0.70,\quad \alpha_{\uparrow}=1.50,\nonumber\\
J_{\mathrm{low}}&=0.0316,\quad \delta_{\mathrm{slow}}=0.005,\nonumber\\
\delta_{\mathrm{worse}}&=0.04.
\end{align}
The worsening test has priority; the first two generations hold because the lookback is incomplete. The three cases respectively re-expand after degradation, contract after low-and-slow progress, or hold the local search extent.

The scale range is approximately 2.3--69.8~pF in $C_m$ and 0.93--27.8~pF in $C_t$: Gaussian search scales, not deterministic steps or hardware resolution.

Scale decisions use only completed $\JPM$ history, without true objective, complex impedance, actual plant parameters, noise level, optimum, diversity statistics, or future samples. OBS and Original otherwise share warm start, population, selection/variation, clipping, scalar channel, and no restart; the frozen $\alpha_{\downarrow}=0.70$ pairing isolates only observation-adaptive scheduling.

\subsection{Scalar-Feedback Baselines}

Standard GA uses a population of 30, two elites, a top-15 parent pool, current-state-centered initial spread 0.12, and fixed mutation scale $[0.08,0.08]^T$. Fixed Small-Step GA retains those settings but uses $[0.008,0.008]^T$ mutation after the first generation. DGD uses $h=[0.006,0.006]^T$, learning rate 0.18, and a gradient-norm clip of 4; its executed probe order is $+C_m$, $-C_m$, $+C_t$, $-C_t$, and center. All three receive scalar $\JPM$ and start from the same applied state as the ALMGA methods.

\subsection{Calibrated Model-Based FF+PI Reference}

Calibrated FF+PI receives complex $Z_{\mathrm{in,meas}}$ and actuator state, reconstructing the load with nominal parameters:
\begin{align}
Y_{\mathrm{sh}}&=-j\frac{\omega C_t}{\omega^2C_tL_t-1},\\
\widehat{Z}_{\mathrm{p}}&=\left(Z_{\mathrm{in,meas}}^{-1}-Y_{\mathrm{sh}}\right)^{-1}
-j\left(\omega L_m-\frac{1}{\omega C_m}\right).
\label{eq:ffpi-load-estimate}
\end{align}
A frozen A--K LUT supplies feedforward. Residual PI uses $[G_{\mathrm{meas}}-1/Z_0,-B_{\mathrm{meas}}]$, $K_p=[1000,700]$, and $K_i=[4000,2800]$; four samples below $|\Gamma_{\mathrm{meas}}|=0.08$ enable PI and four above 0.12 return to SEEK. Sample interval, slew limit, anti-windup gain, and actuator time constant are 2~ms, 100\%/s, 500~s$^{-1}$, and 20~ms.

Nominal-model calibration used 216 clean perturbations and froze after 3/3 clean P01--P03 success, before disturbed outcomes. Its complex input and plant prior make FF+PI an unequal-information engineering reference.

\begin{table*}[!t]
\caption{Controller-Facing Information, Model, and Calibration Requirements}
\label{tab:information}
\centering
\footnotesize
\setlength{\tabcolsep}{3.6pt}
\begin{tabular}{@{}lccc@{}}
\toprule
Requirement & OBS-ALMGA & Original ALMGA & Calibrated FF+PI \\
\midrule
Online feedback & Scalar $\JPM$ & Scalar $\JPM$ & Complex $Z_{\mathrm{in,meas}}$ \\
Nominal model / inversion / LUT & No / No / No & No / No / No & Yes / Yes / Yes \\
Current actuator state & Yes & Yes & Yes \\
Update & Observation-adaptive radius & Predetermined annealing & Inversion + LUT + PI \\
\bottomrule
\end{tabular}
\end{table*}

%% file: sections/05_experimental_setup.tex
\section{Plasma-Specific Evaluation Protocol}

\subsection{Plant, Coverage, and Literature Anchors}

Before robustness testing, a $241\times241$ grid and 16-start bounded SQP selected 579~pF as the smallest integer-$C_m$ limit matching all nine literature anchors with at least 5\% normalized upper headroom, independently of controller outcomes. Table~\ref{tab:protocol} gives the frozen system, budget, criterion, and three constructed steps.

\begin{table}[!t]
\caption{Frozen System and Evaluation Protocol}
\label{tab:protocol}
\label{tab:plant}
\label{tab:steps}
\centering
\footnotesize
\setlength{\tabcolsep}{1.5pt}
\begin{tabular}{@{}p{0.42\columnwidth}p{0.54\columnwidth}@{}}
\toprule
System/protocol item & Frozen value \\
\midrule
$f_0$; $Z_0$ & 13.56~MHz; 50~$\Omega$ \\
$L_{m,\mathrm{nom}}$; $L_{t,\mathrm{nom}}$ & 689; 600~nH \\
$C_m$; $C_t$ & 114--579; 20--205~pF \\
Pre-step record; horizon & 16; 3000 evaluations \\
Strict criterion & $\JPT\leq0.01$ for 8 consecutive samples \\
Failure censor & 3001 evaluations \\
\bottomrule
\end{tabular}
\vspace{0.6ex}
\begin{tabular}{@{}lp{0.55\columnwidth}r@{}}
\toprule
Step & $\Zp$: pre$\to$post ($\Omega$) & $\|\Delta\mathbf{x}^*\|_2$ \\
\midrule
P01 A$\to$C & $19.1+j32.3\to17.9-j13.6$ & 0.8162 \\
P02 D$\to$F & $9.91+j24.7\to10-j16.3$ & 0.7290 \\
P03 G$\to$K & $5.4+j31.6\to5.33-j11.8$ & 0.4645 \\
\bottomrule
\end{tabular}
\end{table}

\begin{figure*}[!t]
\centering
\includegraphics[width=0.90\textwidth]{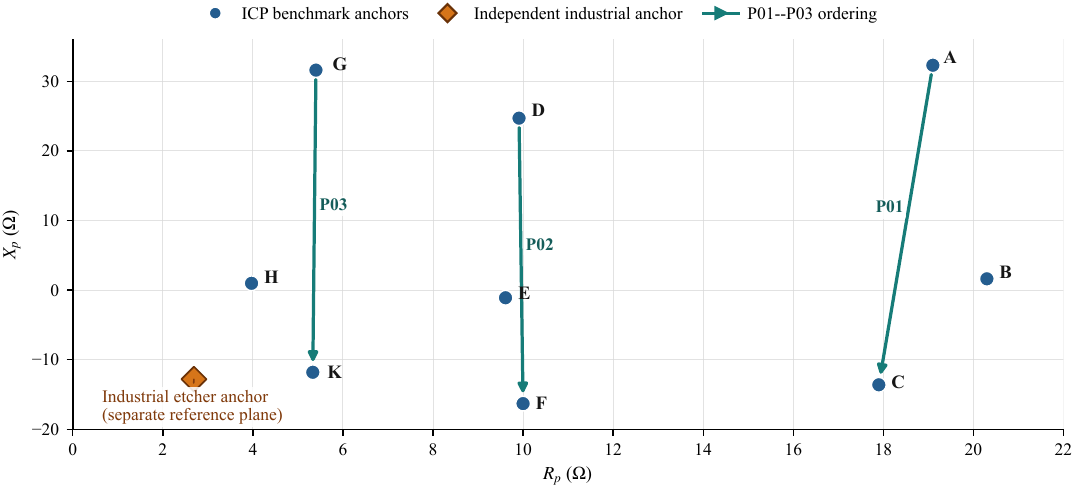}
\caption{Literature-derived ICP load-plane anchors and the constructed P01--P03 steps. The independent industrial-etcher point is a feasibility anchor, not a pooled test step.}
\label{fig:loads}
\end{figure*}

P01--P03 in Fig.~\ref{fig:loads} are synthetic steps from literature-derived load-plane anchors \cite{JurkovEtAl2017}, not measured recipe transients; $\Delta\mathbf{x}^*$ is the normalized displacement between independently computed endpoint optima. The separate $2.69-j12.8~\Omega$ industrial-etcher anchor \cite{LeeEtAl2021} is a feasibility check and is not pooled.

\subsection{Measurement-Disturbance Families}

For Gaussian measurement noise, $\mathbf{v}_k=[v_J,v_R,v_X]^T\sim\mathcal{N}(\mathbf{0},\mathbf{I}_3)$ and
\begin{align}
\JPM(k)&=\max(0,\JPT(k)+s v_J),\label{eq:gaussian-jp}\\
Z_{\mathrm{in,meas}}(k)&=Z_{\mathrm{in,true}}(k)+Z_0s(v_R+jv_X).\label{eq:gaussian-z}
\end{align}
Clean, medium, and high use $s=0$, 0.01, and 0.04. Thus, the medium/high impedance-component standard deviations are 0.5/2~$\Omega$.

For recursive additive measurement drift, the frozen implementation uses
\begin{equation}
\begin{aligned}
\mathbf{d}_k&=0.995\,\mathbf{d}_{k-1}+\mathbf{b}_s+\mathbf{w}_k,\\
\mathbf{b}_s&=\frac{s}{200}\,\mathbf{1}_3,\qquad
\mathbf{w}_k=0.1s\,\mathbf{v}_k,\\
\mathbf{d}_0&=\mathbf{0}_3,\qquad
\mathbf{v}_k\sim\mathcal{N}(\mathbf{0}_3,\mathbf{I}_3),
\end{aligned}
\label{eq:drift}
\end{equation}
where $\mathbf{d}_k=[d_{J,k},d_{R,k},d_{X,k}]^T$. It enters the scalar and complex paths as $\JPM=\max(0,\JPT+d_{J,k})$ and $Z_{\mathrm{in,meas}}=Z_{\mathrm{in,true}}+Z_0(d_{R,k}+jd_{X,k})$. This is sensor-path drift, not plasma-load drift.

For sparse impulses, $h_k\sim\mathrm{Bernoulli}(s)$ and
\begin{equation}
\boldsymbol{\delta}_k=h_k(10s)\operatorname{sign}(\mathbf{v}_k).
\label{eq:impulse}
\end{equation}
An impulse lasts one evaluation. Medium/high hit probabilities are 0.01/0.04, with scalar magnitudes 0.1/0.4 and impedance-component magnitudes 5/20~$\Omega$; the shared symbol $s$ does not make disturbance families equivalent.

\subsection{Matching-Network Parameter Uncertainty and Feasibility}

Only actual $L_m,L_t$ are perturbed. Deterministic rays $(+,+),(+,-),(-,+),(-,-)$ use 0, 2.5, 5, 7.5, and 10\%; the random design draws per plant
\begin{equation}
\delta_m,\delta_t\overset{\mathrm{ind}}{\sim}\mathcal{U}(-a,a),
\qquad a\in\{0.05,0.10\},
\end{equation}
and holds them fixed within a run. Each nonzero tier has 20 paired plants and shared disturbances. The distributions abstract tolerance, calibration, parasitic/model, or operating-condition effects, not measured-population statistics or within-run drift.

Outcome-independent feasibility uses the frozen $241\times241$ grid, 16-start refinement, bounds, and $\JPT\leq0.01$. Of 240 random-study endpoints, 234 are feasible; all six infeasible post-step endpoints occur at $\pm10\%$ and are excluded symmetrically because no bounded controller can meet the threshold.

Controllers share the offline-matched pre-step state; the post-step optimum stays hidden, no controller reads perturbations, and FF+PI retains its nominal inverse.

\subsection{Frozen Paired Evaluation and Inference}

The comparison contains OBS, Original, Standard GA, Fixed Small-Step GA, DGD, and calibrated FF+PI only. OBS uses $\alpha_{\downarrow}=0.70$ without paper-facing retuning.

The 52,860 OBS runs reuse Original environment identifiers: 2,460 nominal disturbance and 51,660 parameter/Gaussian runs, with shared nominal Gaussian rows. Each pair has the same plant, step, initial command, seeds, disturbance, bounds, 3000-evaluation budget, scoring, and feasibility decision; a pre-outcome gate reproduced the frozen implementation.

The matrix crosses $a\in\{0,5,10\}\%$, Gaussian $s\in\{0,0.01,0.04\}$, and P01--P03; $s=0$ is the clean slice, and nominal robustness adds medium/high drift and impulses. Medium/high Gaussian cells use complete $20\times10$ algorithm/disturbance grids. Drift/impulse cells use 100 balanced pairs (20 algorithm and 10 disturbance seeds); DGD/FF+PI use all 10 disturbance seeds, clean stochastic cells use 20 algorithm seeds, and deterministic methods retain their disclosed lower counts.

OBS--Original inference pairs environments. The 2000-repetition bootstrap resamples paired plant clusters with all seeds at nonzero mismatch and paired nominal environments. Recovery is failure-inclusive: strict success is eight true $\JPT\leq0.01$ samples, recovery is the eighth index, and failures remain at 3001 in mean/median/tail summaries. The archive retains all 27 cells and predecessor diagnostics; neither those diagnostics nor disturbed outcomes tune a controller, and no composite score is formed.

%% file: sections/06_results.tex
\section{Results}

\subsection{Primary Combined-Uncertainty Comparison}

\begin{figure*}[!t]
\centering
\includegraphics[width=0.98\textwidth]{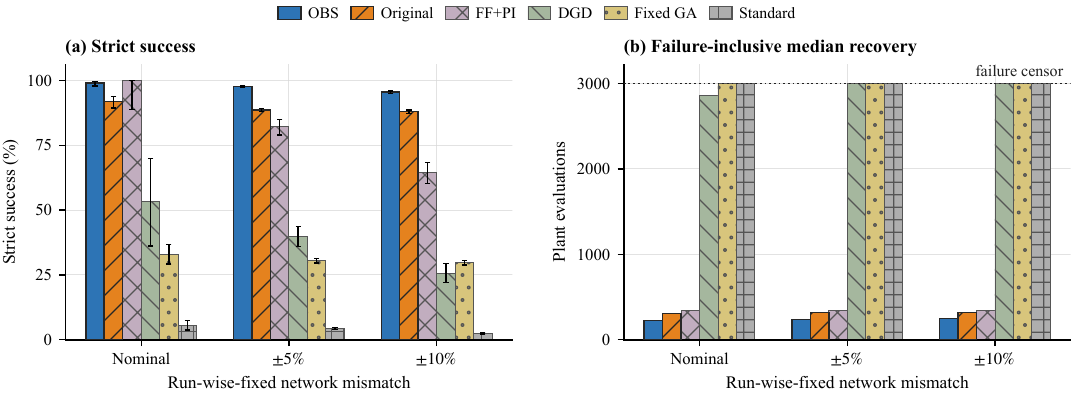}
\caption{Primary comparison under high Gaussian measurement corruption ($s=0.04$) and run-wise-fixed $L_m/L_t$ mismatch. (a) Strict matching-reacquisition success for all six formal methods; bars show Wilson 95\% binomial intervals. (b) Failure-inclusive median recovery in plant evaluations; failed runs contribute 3001 and the dotted line marks this censor. All methods use the common physical-feasibility denominator; evaluation count is not physical latency.}
\label{fig:obs-high-primary}
\end{figure*}

The primary result in Fig.~\ref{fig:obs-high-primary} uses high Gaussian measurement corruption, $s=0.04$, pooled over P01--P03 after outcome-independent feasibility screening. Strict success requires reacquisition and eight consecutive true $\JPT\leq0.01$ samples within the 3000-evaluation horizon, equivalent to the 20-dB return-loss criterion. At nominal network parameters, OBS/Original/FF+PI success is 99.00/91.83/100.00\%, with failure-inclusive medians of 227/309.5/346.5 evaluations. At $\pm5\%$ mismatch, success is 97.56/88.61/82.17\%; at $\pm10\%$, it is 95.45/87.90/64.44\%. Their corresponding mismatch-tier medians are 236/321/347.5 and 247/320/345.5 evaluations. At $\pm10\%$, Standard GA, Fixed Small-Step GA, and DGD reach only 2.57\%, 29.72\%, and 25.56\% success, showing that scalar feedback alone does not explain OBS performance. Failed runs remain at 3001 in the recovery statistic; success and cost are not collapsed into a composite score.

\subsection{Paired OBS--Original Effects}

Table~\ref{tab:obs-original-paired} isolates the scale-schedule change. Here $S$ is strict success in percent, $R$ is failure-inclusive mean recovery, $\Delta S=S_{\mathrm{OBS}}-S_{\mathrm{Orig}}$ in percentage points, and $\Delta R=R_{\mathrm{Orig}}-R_{\mathrm{OBS}}$ in evaluations; positive differences favor OBS. All three pooled mismatch tiers have paired intervals above zero. Across the full 27-cell grid, equal-cell success is 99.087\% versus 96.339\%, a 2.75-point OBS gain, and mean recovery is 279.1 versus 413.6, a 134.5-evaluation reduction. The run-weighted eligible aggregate, retained as context because historical cell sizes differ, is 98.392\% versus 94.333\% success. The complete absolute six-method grid remains in the supporting archive.

\begin{table*}[!t]
\caption{Paired OBS--Original Effects at $s=0.04$}
\label{tab:obs-original-paired}
\centering
\footnotesize
\setlength{\tabcolsep}{2.0pt}
\begin{tabular}{@{}lrrlrrl@{}}
\toprule
Mismatch & $S_{\mathrm{OBS}}$ & $S_{\mathrm{Orig}}$ & $\Delta S$ [95\% CI] & $R_{\mathrm{OBS}}$ & $R_{\mathrm{Orig}}$ & $\Delta R$ [95\% CI] \\
\midrule
Nominal & 99.00 & 91.83 & $+7.17$ [$+5.00,+9.33$] & 358.6 & 693.5 & 334.9 [265.9,403.1] \\
$\pm5\%$ & 97.56 & 88.61 & $+8.95$ [$+6.11,+12.01$] & 422.2 & 783.8 & 361.6 [273.8,452.6] \\
$\pm10\%$ & 95.45 & 87.90 & $+7.56$ [$+3.80,+11.66$] & 513.7 & 788.8 & 275.2 [158.9,389.5] \\
\bottomrule
\end{tabular}
\end{table*}

\subsection{Disturbance, Clean-Mismatch, and Feasibility Checks}

Table~\ref{tab:high} reports the high-severity comparison. Across all 2460 paired nominal-plant runs, OBS reaches 99.756\% strict success versus 98.008\% for Original; failure-inclusive median recovery is 202 versus 234 and mean recovery is 261.6 versus 338.5. By disturbance family, paired OBS--Original changes are $+3.41$ points [95\% CI $+2.38,+4.52$] and $-177.1$ [$-213.2,-143.9$] evaluations for Gaussian corruption, 0 points and $-21.9$ [$-25.1,-18.4$] for sparse impulses, and 0 points and $+78.5$ [$+61.4,+97.7$] for recursive drift. Thus, the recovery advantage does not extend to drift.

\begin{table*}[!t]
\caption{High-Severity Nominal Measurement Robustness (Failure-Inclusive Medians; Failure $=3001$)}
\label{tab:high}
\centering
\footnotesize
\setlength{\tabcolsep}{3.2pt}
\begin{tabular}{@{}lrrrrrr@{}}
\toprule
& \multicolumn{2}{c}{Gaussian high} & \multicolumn{2}{c}{Drift high} & \multicolumn{2}{c}{Impulse high} \\
\cmidrule(lr){2-3}\cmidrule(lr){4-5}\cmidrule(lr){6-7}
Method & $S$ (\%) & Med. & $S$ (\%) & Med. & $S$ (\%) & Med. \\
\midrule
OBS-ALMGA & 99.00 & 227.0 & 100.00 & 282.0 & 100.00 & 186.0 \\
Original ALMGA & 91.83 & 309.5 & 100.00 & 218.0 & 100.00 & 217.5 \\
Calibrated FF+PI & 100.00 & 346.5 & 100.00 & 347.0 & 100.00 & 353.5 \\
Standard GA & 5.33 & 3001 & 21.67 & 3001 & 21.67 & 3001 \\
Fixed Small-Step GA & 32.83 & 3001 & 69.67 & 2440.5 & 100.00 & 1805.0 \\
DGD & 53.33 & 2855.5 & 76.67 & 470.5 & 60.00 & 1390.5 \\
\bottomrule
\end{tabular}
\end{table*}

Both OBS and Original retain 100\% strict success at nominal/$\pm5\%$/$\pm10\%$ clean mismatch, while OBS median recovery is 183.5/187.0/188.0 versus 210.0/208.5/218.0 evaluations. OBS clipping rates of 0.49/7.29/8.14\% are retained in the supporting archive. All nine nominal literature anchors are feasible within the frozen actuator box; six $\pm10\%$ random post-step endpoints are excluded symmetrically because no bounded controller can meet the strict threshold. The separate industrial anchor remains feasible at $(C_m^*,C_t^*)=(339.010,186.177)$~pF but is not pooled.

\subsection{Scenario Exceptions and Scale Diagnostics}

\begin{figure*}[!t]
\centering
\includegraphics[width=0.98\textwidth]{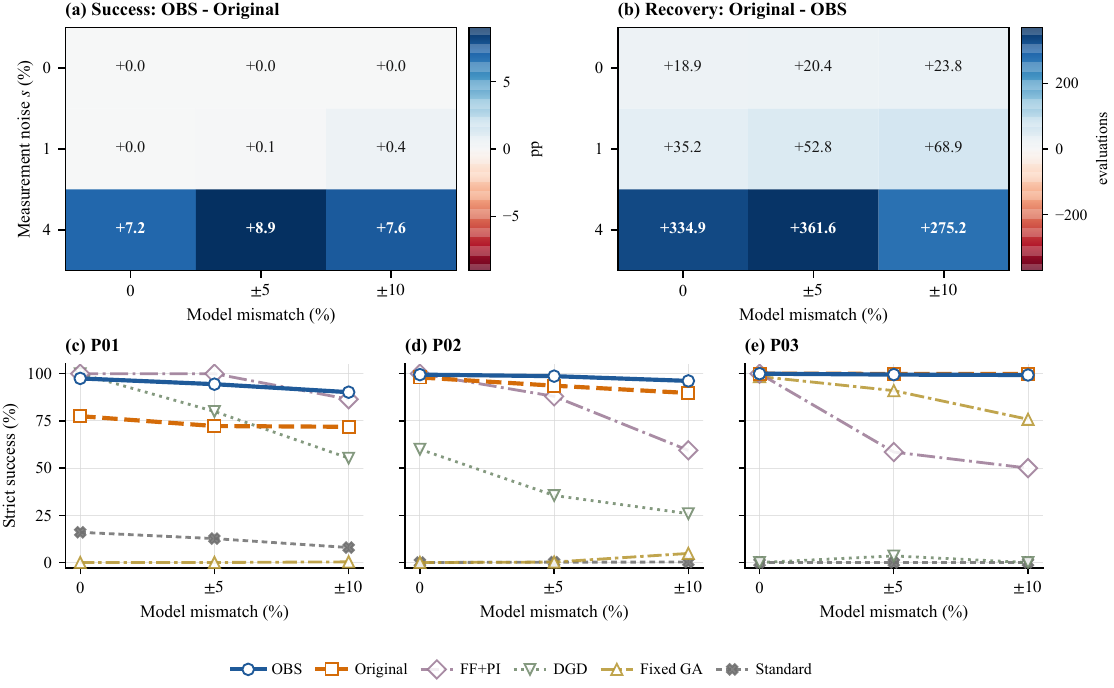}
\caption{Secondary robustness summary. Top: paired OBS--Original strict-success difference and failure-inclusive mean-recovery gain over the complete mismatch/noise grid, pooled across P01--P03; positive values favor OBS. Bottom: scenario-resolved strict success at high Gaussian corruption, showing the P01/P02 gains and the small severe-P03 disadvantage.}
\label{fig:robustness-summary}
\label{fig:scenario-breakdown}
\end{figure*}

In Fig.~\ref{fig:robustness-summary}, at $\pm5\%/\pm10\%$ mismatch, OBS success gains are 22.18/18.32 points for P01 and 5.05/6.41 points for P02. P03 is unfavorable: success is lower by 0.375 points [95\% CI $-0.625,-0.150$] and 0.625 points [$-0.925,-0.325$], while paired mean recovery is 14.6 evaluations slower [$-0.5,+29.9$] and 23.1 slower [$+5.7,+42.5$], respectively.

Across 50,340 eligible OBS runs, all reach $\boldsymbol{\sigma}\leq[0.01,0.01]^T$, with median first fine entry at evaluation 204. The mean effective expansion count is 0.037, and 2.65\% re-expand after contraction. Under high recursive drift, re-expansion rises to 81.3\% and median fine entry to 288. These are associations, not causal explanations of recovery. The archived deterministic-scale ablation and crossover map remain predecessor diagnostics and are not relabeled as OBS evidence.

%% file: sections/07_discussion.tex
\section{Discussion and Limitations}

\subsection{Mechanism and Predecessor Boundary}

OBS and Original share the warm start, current-state-centered micro-population, selection, scalar objective, and bounds; their formal difference is regulation of the local $C_m/C_t$ search extent. Across the equal-weight 27-cell grid, OBS raises strict success by 2.75 points and reduces failure-inclusive mean recovery by 134.5 evaluations. At $s=0.04$, its paired gains span 7.17--8.95 points and 275.2--361.6 evaluations across mismatch tiers. These results support measured progress as useful scale information. They neither prove that an individual scale action causes recovery nor identify an optimal radius or disturbance.

Feedback-based evolutionary parameter control and derivative-free radius adaptation predate this work. The contribution is the RF-specific integration and frozen paired evidence: recent measured scalar reflected-power progression regulates the Gaussian spatial extent of a warm-start local $C_m/C_t$ micro-GA, without gradient history, complex impedance, interpolation models, population diversity, a noise-level estimate, or actual plant parameters. The archived deterministic ablation establishes only the inherited relocation--stabilization foundation; OBS claims derive from its own paired campaign.

\subsection{Information and Circuit/System Interpretation}

Calibrated FF+PI uses complex-impedance sensing, nominal-model inversion, a calibrated map, and PI feedback. This richer prior gives 100\% nominal high-noise success versus 99.00\% for OBS, but under $\pm5\%/\pm10\%$ mismatch OBS reaches 97.56\%/95.45\% versus 82.17\%/64.44\%. The ranking change is consistent with mismatch affecting the inverse and map, but does not assign each failure a cause or compare hardware cost and latency. The much lower Standard-GA, Fixed-Small-Step-GA, and DGD results also show that scalar sensing alone is insufficient; warm start, micro-population, elitism, and scale regulation jointly define OBS.

Fig.~\ref{fig:architecture} and Table~\ref{tab:information} specify the simulation information contract and a literature-grounded detector/conditioning/ADC/controller/actuator sequence. The diagram is an implementation blueprint, not hardware validation or evidence about sensing fidelity, resource cost, or timing.

\subsection{Adverse Conditions}

OBS is not uniformly better. Recursive drift makes mean recovery 78.5 evaluations slower than Original [95\% CI $61.4,97.7$]. Its higher re-expansion rate and later fine entry under high drift are associations, not causal explanations. P03 is a second boundary: at high Gaussian noise and $\pm10\%$ mismatch, OBS loses 0.625 success points [95\% CI $-0.925,-0.325$] and requires 23.1 more mean evaluations [$+5.7,+42.5$]. The claims therefore concern aggregate and P01/P02 robustness, not universal dominance.

\subsection{Evidence Boundary}

This simulation studies post-step reacquisition from an offline matched state, not cold-start identification. The ideal lossless L network omits measured chamber trajectories, component loss, parasitics, frequency error, thermal variation, actuator quantization and motion, communication, and detector dynamics; hence $1-\JP$ is mismatch-limited delivery, not total RF efficiency. P01--P03 are constructed from literature load-plane anchors, measurement corruption is synthetic, recursive sensor drift is not plasma-load change, and $L_m/L_t$ uncertainty is independent and fixed within each run. The outcome-independent screen excludes six infeasible endpoints symmetrically.

OBS is supported only within the frozen population, thresholds, statistic, workspace, disturbances, actuator limits, 3000-evaluation budget, and strict hold. Its $\alpha_{\downarrow}=0.70$ is not a universal optimum. Evaluations are scored plant interactions rather than physical matching time. Measured trajectories, nonideal RF hardware, sensing and actuator dynamics, physical timing, and out-of-workspace tests remain necessary before deployment claims.

%% file: sections/09_conclusion.tex
\section{Conclusion}

OBS-ALMGA regulates the local search extent of a warm-start, current-state-centered 12-member micro-GA from measured scalar reflected-power progress. Under high Gaussian noise and $\pm5\%/\pm10\%$ network mismatch, it reaches 97.56\%/95.45\% strict success, with paired gains of 7.17--8.95 points over Original ALMGA across mismatch tiers. The benefit is broad but not universal: recursive drift slows recovery, and severe P03 cells retain a small disadvantage. The evidence is simulation-only and evaluation count is not physical time. Measured plasma trajectories, RF and actuator nonidealities, hardware timing, and out-of-workspace tests remain necessary.